\documentclass[lettersize,journal]{IEEEtran}
\usepackage{amsmath,amsfonts}
\usepackage{algorithmic}
\usepackage{algorithm}
\usepackage{array}
\usepackage[caption=false,font=normalsize,labelfont=sf,textfont=sf]{subfig}
\usepackage{textcomp}
\usepackage{caption}
\usepackage{stfloats}
\usepackage{url}
\usepackage{verbatim}
\usepackage{graphicx}
\usepackage{cite}
\usepackage{xcolor}
\usepackage{booktabs}
\usepackage{tabularx}
\usepackage{array}
\usepackage{ragged2e}
\usepackage{makecell}
\colorlet{blue}{black}
\makeatletter

\newcolumntype{M}[1]{>{\RaggedRight\arraybackslash}m{#1}}

\newcolumntype{Y}{>{\RaggedRight\arraybackslash}X}

\begin{document}

\title{Hierarchical Adaptive Token Offloading for Device-Edge Collaborative LLM Inference with Speculative Decoding}

\author{Zengzipeng Tang, Yuxuan Sun,~\IEEEmembership{Member,~IEEE,} Jialin Dong,
\\Sheng Zhou,~\IEEEmembership{Senior Member,~IEEE,}
Zhisheng Niu,~\IEEEmembership{Fellow,~IEEE} 
\thanks{Z. Tang, Y. Sun (Corresponding Author) are with the School of Electronic and Information Engineering, Beijing Jiaotong University, Beijing 100044, China. (e-mail:\{zzptang, yxsun\}@bjtu.edu.cn)}
\thanks{J. Dong, S. Zhou, Z. Niu are with Department of
Electronic Engineering, Tsinghua University, Beijing 100084, China, and the Beijing National Research Center for Information Science and Technology (e-mail: djl23@mails.tsinghua.edu.cn, \{sheng.zhou,niuzhs\}@tsinghua.edu.cn).}
}

\maketitle

\begin{abstract}
Intelligent end devices, such as robots, vehicles, and drones, increasingly require latency-sensitive and computation-intensive large language model (LLM) inference services. Token offloading enables collaborative inference between end devices and edge servers across both prefill and decode. During prefill, prompt tokens are partitioned into chunks and routed to suitable nodes for processing and KV cache construction. During decode, speculative decoding allows device-side small models to generate draft tokens, which are offloaded to an edge-side target model for parallel verification. However, prefill and decode compete for shared computing, communication, and storage resources, while speculative decoding introduces frequent device-edge interactions and rapidly varying draft-token states. The scheduling machanism needs to simultaneously adapt to system-wide resource variations and fine-grained token-generation dynamics.
In this article, we propose a hierarchical adaptive token offloading (HATO) framework for device-edge collaborative LLM inference. The framework maximizes system-wide token throughput subject to target-model output quality, device energy budgets, and per-request latency constraints. At the task level, a load-adaptive scheduler dynamically allocates resources between prefill and decode according to the system load and determines prompt-token chunk routing. Within the allocated decode resource budget, token-level scheduling adaptively controls draft-token offloading and pipelined multi-user verification during decode. Through a case study, we demonstrate the system-wide token throughput gains of HATO under varying system loads and increasing numbers of concurrent devices.
\end{abstract}


\section{Introduction}

Large language models (LLMs) are increasingly deployed to support embodied agents, such as robots, vehicles, and drones, in smart industry, intelligent transportation, and smart city services. These agents continuously generate latency-sensitive, computation-intensive, and privacy-sensitive LLM inference tasks close to the physical environment\cite{3kaibinhuang,2AIGC,wc1,wc2}. However, resource-constrained end devices cannot independently execute capable LLMs, whereas edge servers offer greater computing and memory capacity but must serve multiple devices. Computing power networks integrate these heterogeneous device-edge resources and enable collaborative LLM inference under quality-of-service (QoS) constraints. 
\textcolor{blue}{Representative application scenarios include 
smart manufacturing, intelligent transportation, and smart 
cities. In smart manufacturing, industrial robots and drones 
generate requests involving fault descriptions and operation 
logs. Device-side small language models (SLMs) perform context summarization and 
preliminary fault interpretation, while edge-side LLMs support 
complex fault reasoning and production planning. In intelligent 
transportation, vehicles and roadside units process traffic 
events and vehicle states. SLMs handle local context processing 
and time-sensitive draft generation, while LLMs enable 
cooperative planning and decision support. In smart cities, 
smart sensors, service robots, and IoT agents generate requests 
involving environmental information and service records. 
SLMs perform local request understanding and simple reasoning, 
while LLMs undertake knowledge-intensive reasoning, cross-event 
analysis, and service coordination.}
In these applications, local perception modules convert raw sensory observations into textual or structured inputs for collaborative LLM inference.


Generally, end devices execute lightweight SLMs close to data sources, while edge servers host more capable LLMs for computation-intensive inference. Device-edge collaboration can be realized through \emph{token offloading}, which dynamically assigns token-associated computation and inference-state transfers between devices and edge servers across the two stages of LLM inference. During prefill, prompt tokens are partitioned into chunks and routed to suitable nodes for processing and KV cache construction. During decode, \emph{speculative decoding} (SD) allows device-side SLMs to generate multiple draft tokens for parallel verification by an edge-side target LLM \cite{5SD}. SD is particularly promising for device-edge collaboration because it preserves the output distribution of the target LLM while exploiting heterogeneous device–edge computing, communication, and storage resources to improve system-wide token throughput \cite{6edgellm}.

\begin{figure*}[!t]
\centering
\includegraphics[width=0.9\textwidth]{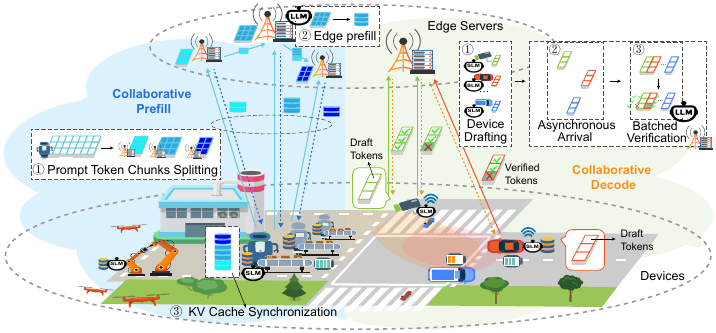}
\vspace{-0.1cm}
\caption{Illustration of device-edge collaborative LLM inference with prompt chunk offloading and speculative decoding.}
\vspace{-0.1cm}
\label{fig1-system}
\end{figure*}

Token throughput, measured by the number of valid output tokens produced per unit time, is a primary system-level metric for evaluating the efficiency of LLM serving systems. The objective is therefore to maximize system-wide token throughput subject to output quality, device energy budgets, and per-request latency constraints. Token offloading in device–edge collaborative inference involves decisions at two scales. 
At the task level, request arrivals, prompt lengths, and aggregate prefill-decode (P/D) workloads vary over time, requiring adaptive collaboration-node mapping, prompt-chunk routing, and allocation of shared computing, communication, and storage resources \cite{9mooncake}.
At the token level, draft lengths, token acceptance rates, and transmission and verification readiness vary across successive SD rounds, requiring fine-grained adaptation of draft-token offloading and multi-user batched verification. The different decision scales of system-wide resource allocation and per-token scheduling motivate a hierarchical mechanism.

Existing studies have explored model deployment and inference offloading\cite{10,dong}, resource allocation\cite{7DS,8,yzhang1}, and device-edge speculative decoding\cite{12gelato,dip,13dssd}. However, most schemes operate at the task level and cannot capture token-level generation dynamics, potentially causing redundant computation and transmission, inefficient batch verification, and prefill-decode resource imbalance.

In this article, we propose \textit{hierarchical adaptive token offloading} (HATO), a two-level scheduling framework for device-edge collaborative LLM inference over computing power networks. 
\textcolor{blue}{Building upon our previous studies on
entropy-aware adaptive token offloading~\cite{12gelato} 
and multi-user pipelined verification~\cite{dip}, 
HATO further addresses the interdependence between 
P/D resource allocation and token-level inference 
efficiency through KV-aware resource coordination 
and cross-layer feedback.}
At the \textit{task level}, HATO monitors the system load and dynamically allocates computing, communication, and storage resources between prefill and decode. It further determines the routing of prompt token-chunks for sequential chunked-prefill, KV cache construction and migration. Within the allocated decode resource budget, the \textit{token-level} scheduler adapts draft-token generation and offloading based on uncertainty measures, while coordinating batched verification across multiple devices. Through the joint adaptation of coarse-grained resource allocation and fine-grained token scheduling, HATO improves system-wide token throughput while preserving target-model output quality and satisfying per-request latency and device energy constraints.

\section{System Model, Metrics and Key Challenges for Device-Edge Collaborative LLM Inference}

Fig.~\ref{fig1-system} illustrates a device-edge collaborative LLM inference system consisting of multiple end devices and edge servers. End devices generate inference requests, maintain local contexts, and host lightweight SLMs, whereas edge servers provide shared computing and memory resources for executing more capable target LLMs. The devices communicate with the edge servers through wireless links whose available bandwidth and transmission latency may vary over time.

\emph{Token offloading} refers to the dynamic assignment of token-associated computation and inference-state transfers between end devices and edge servers throughout the prefill and decode stages. Unlike conventional request-level offloading, which assigns an entire inference request to a single execution node, token offloading makes finer-grained decisions regarding where prompt-token chunks are processed and where draft tokens are generated, transmitted, and verified.

During prefill, an input prompt is partitioned into multiple token chunks that are processed sequentially at the local device or selected edge servers. For each chunk, the assigned node performs prefill computation using the KV cache accumulated from all preceding chunks and then updates the cache for subsequent processing. When consecutive chunks are assigned to different nodes, the accumulated KV cache is transferred to the next processing node. After all chunks have been processed, the complete KV cache is placed at the node responsible for decode. Consequently, prefill token offloading jointly determines prompt-chunk partitioning, sequential processing locations, transmission routes, and KV cache migration.

\textcolor{blue}{Regarding KV-cache compatibility, two cases are considered. For nodes deploying the same model with compatible KV-cache configurations, the accumulated KV cache can be directly transferred and reused. For different-sized models within the same model family, selective KV-cache reuse can potentially be achieved through several adaptation strategies, including layer-wise representation matching, learned linear or nonlinear projections of key-value representations, attention-head alignment and dimensionality adaptation, and selective reuse with local recomputation of unmatched layers.}


During decode, end devices and edge servers collaborate through a speculative decoding workflow. In each decoding round, a device-side SLM autoregressively generates a sequence of draft tokens. The draft sequence is then transmitted to an edge-side target LLM, which verifies multiple draft tokens in parallel through a single forward pass. The accepted draft-token prefix becomes valid output produced by the target LLM, whereas a rejected token terminates the accepted prefix and triggers target-model correction before the next speculative decoding round. Therefore, decode-stage token offloading determines how many draft tokens should be generated, when they should be transmitted to the edge, and how draft sequences from multiple devices should be organized for target-model verification. At an edge server, draft sequences arriving asynchronously from multiple devices are queued and grouped into verification batches according to their readiness times, sequence lengths, and latency requirements. Batched verification improves resource utilization efficiency by jointly processing multiple draft sequences, but may also introduce queueing, padding, and synchronization overhead.

Within this collaborative framework, prefill and decode form a coupled service pipeline. Prefill controls the rate at which requests become ready for decode, whereas decode determines the rate at which valid output tokens are produced while continuously consuming resources that may otherwise be allocated to newly arriving prefill tasks. The two stages share the computing, communication, and storage resources. Therefore, these resources need to be jointly allocated between prefill and decode according to their dynamically changing workloads and service requirements.

\subsection{Performance Metrics}

The objective is to maximize system-wide token throughput while preserving target-model output quality and satisfying both per-request latency constraints and device energy budgets.

\textit{System-wide token throughput} is the primary metric for characterizing the service efficiency of collaborative LLM inference. It is defined as the number of valid output tokens verified by the target LLM and delivered to all devices per unit time. 
For each individual request, time to first token (TTFT) measures the duration from the arrival of a request to the delivery of its first target-verified output token, whereas time per output token (TPOT) measures the average interval between successive valid output tokens after the first token has been produced. However, maximizing aggregate throughput does not necessarily guarantee satisfactory TTFT or TPOT for every request. For example, waiting for a larger verification batch may improve edge-server utilization and aggregate throughput but increase TPOT for draft sequences that are already ready. Therefore, token throughput should be maximized subject to the latency requirements of individual requests. 

\textit{Output quality} can be evaluated using task-specific metrics, such as accuracy or exact match for reasoning tasks and semantic similarity or generation-quality metrics for open-ended tasks. Under standard SD, draft tokens are accepted only after verification by the target LLM, ensuring that the final output distribution is consistent with that of the target LLM. Therefore, in the considered framework, once the target LLM is selected, the output quality can be guaranteed.

\textit{Device energy consumption} mainly arises from local SLM execution and wireless transmission. Following a steady-state power model, the energy consumed by an operation can be calculated as its execution or transmission time multiplied by the corresponding steady-state power. Generating longer draft sequences may increase local computation energy, whereas frequent draft offloading may increase wireless transmission energy. Meanwhile, both operations contribute to TTFT or TPOT. These metrics jointly characterize throughput, latency, quality, and energy tradeoffs in collaborative LLM inference.

\subsection{Key Challenges}

\textit{Coupled prefill-decode resource dynamics:}
Prefill and decode share the computing, communication, and memory resources of the device-edge system. Allocating more resources to prefill allows queued requests to complete prompt processing and enter decode more quickly, but reduces the capacity available for ongoing token generation and target-model verification. Conversely, allocating excessive resources to decode may improve the TPOT of active requests while causing the prefill queue and TTFT of newly arriving requests to increase. The appropriate prefill-decode resource division therefore depends jointly on request arrivals, prompt lengths, the prefill queue, the number of active decode requests, draft-verification workloads, and available resources.

\textit{Cross-node distributed prefill:}
A prompt token chunk may be processed locally or offloaded to an edge server. Different execution choices result in different combinations of local computation time, wireless transmission delay, edge computing load, available memory, and KV cache migration overhead. Moreover, KV-cache segments generated by distributed nodes may become available asynchronously and must be transferred and assembled before subsequent generation can proceed. Prompt chunk partitioning and routing therefore cannot be determined independently of the processing location, communication conditions, KV cache synchronization cost, and location of the subsequent decode stage.

\textit{Efficient token drafting and offloading:}
The efficiency of SD depends strongly on whether the draft tokens generated by the SLM will be accepted by the target LLM. Generating and transmitting a longer draft sequence can amortize device-edge interaction and verification overhead when most draft tokens are accepted. However, when the draft sequence has high generative uncertainty, draft tokens may be rejected, resulting in redundant local computation, unnecessary transmission, and wasted verification capacity. Since token uncertainty  evolves with the generated context, a draft length or offloading policy fixed at request arrival cannot remain efficient throughout the entire decoding process.

\textit{Asynchronous multi-user batched verification:}
Draft sequences from different devices become ready at different times and may have heterogeneous lengths, uncertainty levels, and TPOT requirements. Immediately verifying each sequence separately can lead to small batches and poor target-model utilization, whereas waiting for more requests can improve batching efficiency but increase queueing delay. Variable draft lengths may further introduce padding and synchronization overhead within a verification batch. The scheduler needs to jointly determine which draft sequences should be offloaded, when verification should be triggered, and which devices should be grouped into the same batch.

These challenges arise at two distinct decision scales. Prefill-decode resource allocation and prompt-chunk routing depend on aggregate system workloads, available computing, communication, and storage resources, and request-level characteristics. These decisions operate at a relatively coarse time scale upon arrival of task requests. In contrast, draft-token uncertainty, draft length, transmission readiness, verification queues, and batch composition change across successive decoding rounds and require fine-grained token-level adaptation.

\begin{figure}[!t]
    \centering
    \includegraphics[width=0.9\columnwidth]{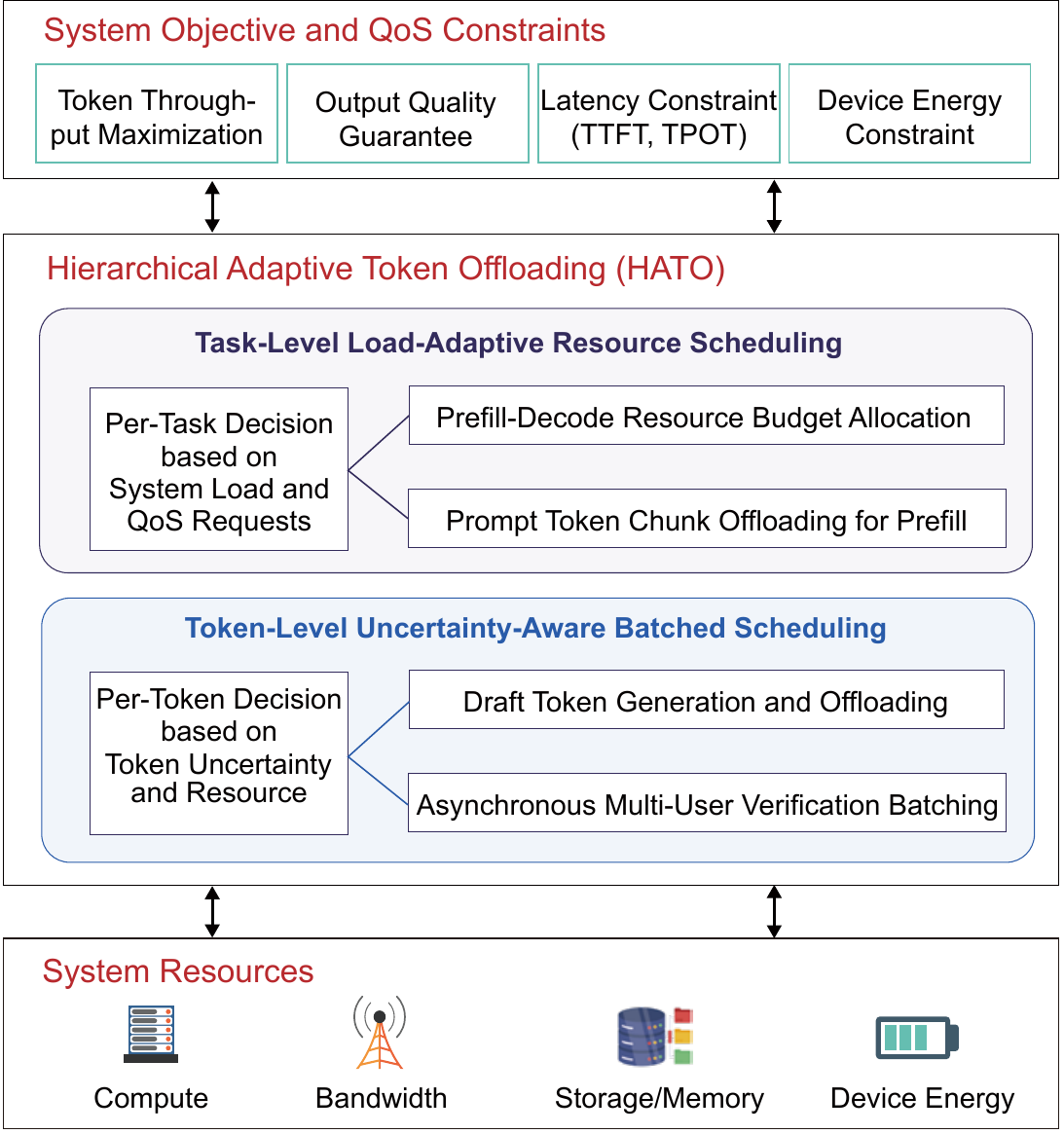} 
    \caption{Hierarchical adaptive token offloading framework.}
    \vspace{-0.5cm}
    \label{HATO}
\end{figure}

This observation motivates a hierarchical adaptive token offloading (HATO) scheduling framework, as shown in Fig. \ref{HATO}. The task-level scheduler performs load-adaptive resource scheduling by allocating computing, communication, and storage budgets between prefill and decode and determining the routing of prompt-token chunks during distributed prefill. Within the resulting decode resource budget, the token-level scheduler uses generative-entropy information to adapt draft-token generation and offloading and coordinates asynchronous multi-user batched verification. Sections III and IV present the task- and token-level scheduling mechanisms, respectively.

\section{Task-Level Load-Adaptive Resource Scheduling}

The task-level scheduling layer operates at a relatively coarse time scale and coordinates the shared computing, communication, and storage resources of the device-edge system. It addresses two coupled decisions: dynamically partitioning resources between prefill and decode according to their aggregate workloads, and routing prompt-token chunks for distributed prefill under the resulting prefill resource budget. 

The key state variable at this layer is the system load, which reflects the utilization and availability of computing, communication, and storage resources. It directly reflects the intensity of resource contention between prefill and decode. Under a low system load, sufficient capacity is generally available to support both stages. In contrast, a high load amplifies the impact of an imbalanced resource allocation and may lead to prefill backlog or decode congestion. Variations in system load therefore provide the primary basis for determining whether the current prefill-decode resource allocation remains appropriate.

Upon each task arrival, the scheduler updates current system load and measures its deviation from the load recorded at the latest scheduling epoch. If the deviation remains below a predefined threshold, the existing allocation is retained to avoid unnecessary system-wide reconfiguration. Once the deviation exceeds the threshold, a new scheduling epoch is triggered. The trigger condition can be designed using Lyapunov-based event-triggered control, where reoptimization is invoked only when the predicted Lyapunov drift exceeds a prescribed stability bound. The scheduler then jointly considers current prefill and decode workloads and reallocates computing, communication, and storage resources. The resulting resource budgets remain active until next scheduling epoch. \textcolor{blue}{The token-level scheduler feeds back its 
observed decoding throughput, whose ratio to the predicted 
throughput is used to update the decode capacity estimate 
for subsequent task-level resource allocation.}

Within the allocated prefill resource budget, the scheduler constructs a finite set of feasible device-edge execution routes for each newly arrived request according to network connectivity, model deployment, available resources, and latency requirements. For each route, it jointly determines the prompt token partition, the ordered execution path across participating nodes, the assignment of consecutive prompt chunks, and the placement of model-specific KV cache states. Together, these decisions constitute a candidate prefill plan. They are inherently coupled because causal attention requires prompt chunks to be processed sequentially along the selected route. Each node receives the prefix KV cache, appends the newly generated KV states, and forwards the updated cache to the next node.

Each candidate plan is evaluated in terms of prefill computation time, prompt-transmission cost, accumulated KV cache transfer overhead, KV cache synchronization overhead, memory consumption, and TTFT feasibility. Its impact on the resources available for decode is also considered, since a plan with a short standalone prefill latency may reduce the overall token-generation capacity. This joint routing and resource-allocation problem can be formulated as a mixed-integer optimization problem and addressed using relaxation-based optimization, decomposition methods, or learning-assisted heuristics, depending on the required solution accuracy and scheduling latency. The scheduler selects the plan with the highest predicted contribution to system-wide token throughput while satisfying the resource and QoS requirements. If no feasible plan satisfies these requirements, the request remains in the prefill queue until sufficient resources become available.

After a plan is selected, the participating nodes execute the assigned chunks in causal order and progressively transfer the required prefix KV cache states. Incremental or layer-wise KV cache transmission can overlap communication with prefill computation. The complete KV cache is then ordered, synchronized, and placed at the edge node responsible for subsequent decode, thereby reducing additional migration costs.
\begin{figure*}[!t]
    \centering
    \includegraphics[width=0.8\textwidth]{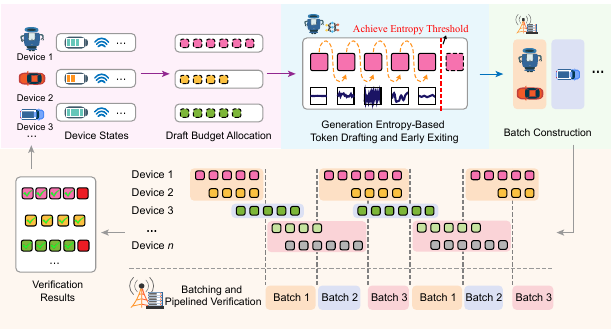} 
    \caption{Workflow of Token-Level Uncertainty-Aware Batched Scheduling.}
    \vspace{-0.3cm}
    \label{dflow}
\end{figure*}

\section{Token-Level Uncertainty-Aware Batched Scheduling}

Given the decode resource budget determined by the task-level scheduler, the token-level layer coordinates fine-grained SD across successive decoding rounds. As shown in Fig. \ref{dflow}, it adapts draft-token generation and offloading according to generative uncertainty, request-specific latency requirements, network conditions, and the availability of shared verification resources. It further groups asynchronously arriving draft sequences from multiple devices into verification batches by jointly considering their readiness times, sequence lengths, and TPOT urgency. Within the allocated resource budget, the token-level layer jointly optimizes draft-token generation, offloading, and multi-user verification to maximize the rate of target-verified token generation subject to TPOT, memory, and device energy constraints.

During each decode round, the SLM first determines a reference draft-token budget according to the available resources and the long-term device energy constraint. To enforce the long-term energy budget without requiring future system information, a virtual energy queue records the accumulated difference between the actual energy consumption and the prescribed budget. Based on Lyapunov drift-plus-penalty optimization, the long-term stochastic problem is converted into an online decision for each decoding round. The reference budget is selected by balancing the expected number of valid output tokens against the current energy deficit. A low energy deficit permits more aggressive drafting, whereas an increasing deficit gradually reduces the draft budget to maintain long-term energy stability. The SLM then monitors the generative entropy of each draft token, which indicates its uncertainty and expected acceptance rate. This forms a nested adaptation mechanism: the Lyapunov-based decision provides a reference upper bound for the draft sequence, while token-level entropy determines how much of this budget should actually be used. When the entropy exceeds a predefined threshold, indicating higher generation uncertainty, drafting is terminated to avoid unnecessary local computation and token transmission.

For multi-user inference, draft sequences are organized into verification batches and processed through a draft-verification pipeline. Devices assigned to the same batch generate draft tokens concurrently, while the target LLM verifies the batches sequentially. Draft generation for a later batch proceeds in parallel with the verification of an earlier batch, forming a pipelined execution pattern that improves the utilization of both device-side SLMs and the shared target LLM.

The batch configuration jointly determines the number of batches, request assignment, and pipeline timing. Its efficiency depends on the largest draft length and context length within each batch, since shorter sequences require padding during parallel verification. A batch also cannot enter verification until all assigned requests complete local generation and transmission, making its readiness time dependent on the slowest request.
The problem can be formulated as a fractional mixed-integer optimization that maximizes the expected number of accepted tokens per pipeline span. A practical solution scans the candidate numbers of batches and alternately optimizes request-to-batch assignment and draft-token lengths, while binary reformulation and Dinkelbach’s method can be used to handle the integer decisions and fractional objective.
The scheduler therefore groups requests with compatible draft lengths and readiness characteristics while satisfying TPOT and memory constraints.

The resulting batch and pipeline configuration can be reused across successive decode rounds while the workload remains stable. When request characteristics, communication conditions, or verification pressure change substantially, the token-level layer updates the draft lengths, batch assignments, and pipeline timing accordingly.

\section{Case Study}

{This section evaluates how the two scheduling layers of HATO
jointly improve the sustainable service capacity of device-edge
collaborative LLM inference. The evaluation follows the
hierarchical operation of HATO: the task-level scheduler first
adapts the prefill-decode resource allocation to changing
system loads, after which the token-level scheduler utilizes
the resulting decode budget to coordinate adaptive draft
offloading and multi-user verification. We further evaluate
the QoS-aware goodput under varying request arrival rates.
Together, the three experiments demonstrate the effectiveness
of HATO in improving system-wide token throughput and
QoS-aware service capacity.} 

\begin{figure}[!t]
    \centering
    \includegraphics[width=\columnwidth]{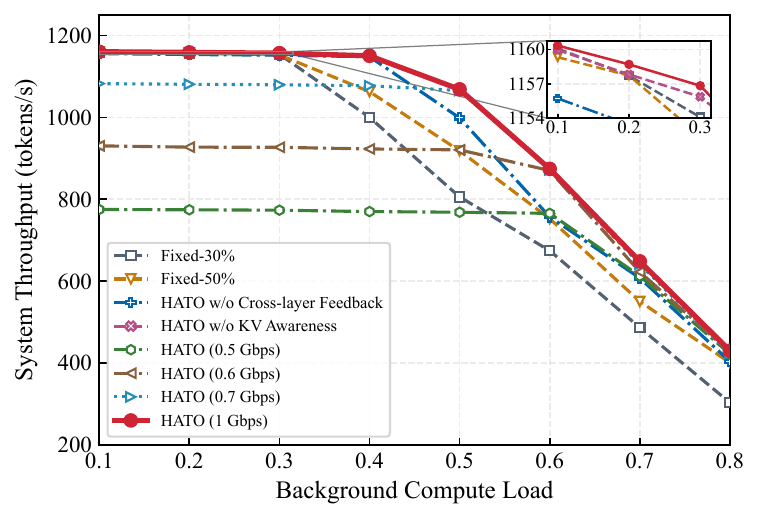} 
    \vspace{-0.5cm}
    \caption{\textcolor{blue}{System token throughput under task-level load-adaptive resource scheduling.}}
    \vspace{-0.5cm}
    \label{p}
\end{figure}

{The inference workload is constructed using the GSM8K 
dataset, with Qwen2.5-0.5B-Instruct as the device-side 
SLM and Qwen2.5-7B-Instruct as the edge-side target LLM.}
\textcolor{blue}{We adopt a profiling-driven evaluation on an NVIDIA RTX 4090 GPU. Different levels of available 
edge computing resources are emulated using NVIDIA 
Multi-Process Service (MPS), under which the target-model 
prefill and verification latencies are profiled with 
varying batch sizes and sequence lengths~\cite{12gelato,dip}. Draft generation 
and target-model verification are performed with actual 
model inference, providing token acceptance and generation 
statistics for the evaluation. The system-level evaluation integrates actual speculative decoding traces with the profiled target-model latencies 
and analytical models of device computation and 
communication costs.}


\subsection{Task-Level Scheduling Performance}
{The average compute load ratio represents the fraction 
of computing resources occupied by background workloads 
and varies from 0.1 to 0.8, with the remaining resources 
available for collaborative prefill and decode. }
\textcolor{blue}{Requests follow a Poisson 
arrival process at 9.26 requests/s, corresponding to 80\% 
of the reference service capacity under light load.}
The prompt and output lengths are set to 256 and 128 tokens, 
respectively. 
\textcolor{blue}{For distributed prefill, communication links along the selected
prompt-chunk routing paths adopt a default effective
transmission capacity of 1 Gbps. KV-cache transfer is
supported between nodes with compatible model configurations,
with a default remote KV cache generation ratio of 70\%. }

\textcolor{blue}{We compare HATO with two fixed P/D resource allocation schemes assigning 30\% and 50\% of the 
available computing resources to prefill. We further consider \textit{HATO w/o Cross-layer Feedback}, which relies on offline capacity estimates without cross-layer feedback, and \textit{HATO w/o 
KV Awareness}, which disregards KV migration costs in resource allocation.
To evaluate the impact of communication conditions, we vary
the effective link capacity among 0.5, 0.6, 0.7, and 1 Gbps.}

\textcolor{blue}{As shown in Fig.~\ref{p}, HATO achieves higher system throughput through adaptive P/D resource allocation informed by cross-layer feedback, with more pronounced gains under moderate and high background loads. Limited link capacity restricts the throughput achievable
by HATO, demonstrating the importance of coordinating computing
and communication resources in task-level scheduling.}

\begin{figure}[!t]
    \centering
    \includegraphics[width=\columnwidth]{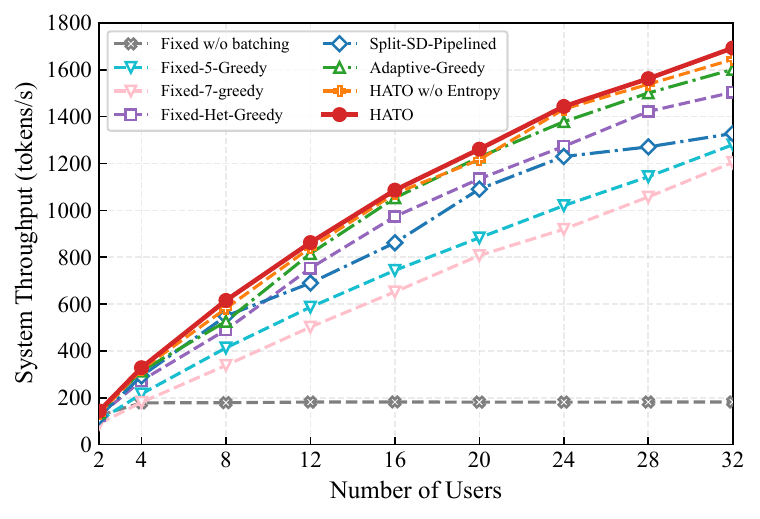} 
    \vspace{-0.5cm}
    \caption{\textcolor{blue}{System token throughput with token-level uncertainty-aware draft offloading and batched verification.}}
    \vspace{-0.5cm}
    \label{d}
\end{figure}


\subsection{Token-Level Scheduling Performance}
\textcolor{blue}{We next evaluate token-level scheduling with the available 
decode resource ratio fixed at 0.6 and the number of 
concurrent users varying from 2 to 32. Four device types 
are considered, with computing capacities of 50, 150, 225, 
and 300 GFLOPS and corresponding long-term average energy 
budgets of 0.2, 0.3, 0.4, and 0.5 J per decoding round. The device-edge wireless bandwidth, uplink transmit power, 
and noise power spectral density are set to 20 MHz, 23 dBm, 
and $-174$ dBm/Hz, respectively. 
}


\textcolor{blue}{We consider \textit{Fixed w/o Batching}, which adopts 
device-specific fixed draft lengths of 2, 3, 4, and 6 
without batching, and \textit{Fixed-Het-Greedy}, which employs 
greedy batching. 
\textit{Fixed-5-Greedy} and \textit{Fixed-7-Greedy} adopt 
homogeneous draft lengths of 5 and 7 with greedy batching, 
respectively. We further consider \textit{Split SD + Pipelined Batching}, 
which groups devices into pipelined batches with energy constraint, and \textit{Adaptive 
+ Greedy Batching}, which adopts uncertainty-aware adaptive 
drafting. \textit{HATO w/o Entropy} 
disables entropy-guided early stopping to assess its 
individual contribution.}

\textcolor{blue}{As shown in Fig.~\ref{d}, HATO achieves better throughput scalability by combining adaptive draft-length selection with pipelined multi-user verification under long-term device energy constraints. Regarding energy consumption, HATO achieves a mean energy-to-budget ratio of 0.895, satisfying the long-term average energy constraint. Compared with HATO w/o Entropy, entropy-guided early stopping further reduces energy consumption by 7.1\% by avoiding unnecessary computation and transmission.}

\begin{figure}[!t]
    \centering
    \includegraphics[width=\columnwidth]{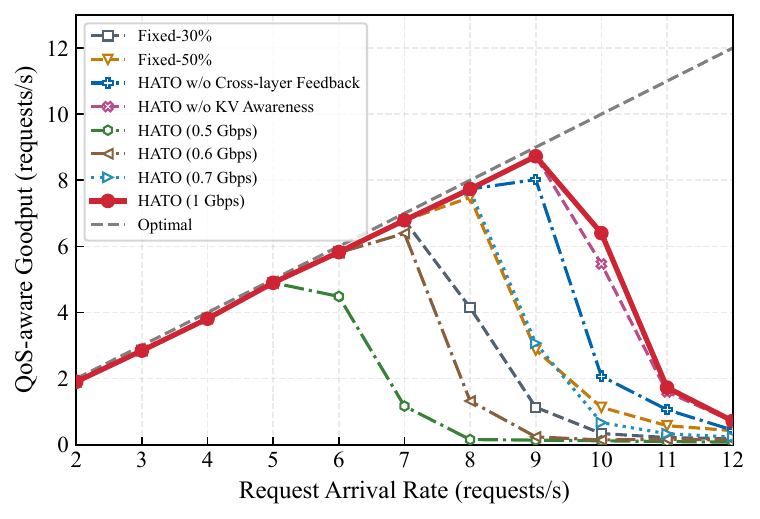} 
    \caption{\textcolor{blue}{QoS-aware goodput under varying request arrival rates.}}
    \vspace{-0.5cm}
    \label{qos}
\end{figure}

\textcolor{blue}{Finally, to evaluate the end-to-end QoS performance of the two scheduling layers,  
we fix the background compute load at 0.4 and vary the 
request arrival rate from 2 to 12 requests/s. QoS-aware 
goodput is defined as the number of completed requests 
satisfying both TTFT and TPOT requirements per second, 
with thresholds of 5 s and 50 ms/token, respectively. We adopt the same schemes as in Fig.~\ref{p}, with
\textit{Optimal} representing where goodput equals
the request arrival rate.}
\textcolor{blue}{As shown in Fig.~\ref{qos}, HATO maintains
goodput closer to the ideal reference over a wider range of
request arrival rates. The results further demonstrate that
limited link capacity restricts the QoS-aware service capacity
under intensive workloads.}

\section{Conclusion and Outlook}
This article proposes a HATO framework for device-edge collaborative LLM inference. The task-level layer performs task-aware routing and adjusts prefill and decode resource budgets, while the token-level layer controls adaptive drafting and multi-user verification based on the SD workflow. The case study demonstrates the effectiveness of coordinated optimization under dynamic workloads and multi-user scenarios.

Future collaborative LLM inference systems are expected to evolve from static deployment patterns toward large-scale computing networks with highly dynamic resources. Mobility, time-varying wireless channels, and elastic computing capacity will require predictive and proactive scheduling across geographically distributed nodes. 
Meanwhile, the growing heterogeneity of multimodal LLMs and SLMs will complicate model selection, cross-model collaboration, and distributed KV cache management. 
Furthermore, multimodal inference will involve diverse data modalities, heterogeneous computational demands, and modality-specific intermediate states, requiring cross-modal resource scheduling.
Integrating collaborative inference with AI-native networking and computing-power infrastructures may ultimately enable scalable, low-latency, and resource-efficient LLM services for next-generation intelligent applications.

%


 




\bibliographystyle{IEEEtran}
\bibliography{IEEEabrv,reference}

\vfill

\end{document}